\documentclass[10pt, conference, a4paper]{IEEEtran}
\usepackage[table]{xcolor}
\usepackage{multirow}
\usepackage{orcidlink}
\usepackage{booktabs}
\usepackage{cite}
\usepackage{amsmath,amssymb,amsfonts}
\usepackage[nolist,nohyperlinks]{acronym}
\usepackage[inline]{enumitem}
\usepackage[detect-weight=true, detect-family=true]{siunitx}
\usepackage{algpseudocode}
\usepackage{algorithm}
\usepackage{svg}
\usepackage{multirow}
\usepackage{balance}
\usepackage{graphicx}
\usepackage[nameinlink, capitalise]{cleveref}
\usepackage[usestackEOL]{stackengine}
\DeclareSIUnit\ohm{\ensuremath\Omega}
\DeclareSIUnit\db{dB}
\DeclareSIUnit{\belmilliwatt}{Bm}
\DeclareSIUnit{\bel}{B}
\DeclareSIUnit{\bitpersecond}{bps}
\DeclareSIUnit{\samplepersecond}{Sps}
\DeclareSIUnit{\nothing}{\relax}
\usepackage[percent]{overpic}
\usepackage[export]{adjustbox}

\usepackage{pifont}

\DeclareSIUnit\ohm{\ensuremath\Omega}
\DeclareSIUnit\db{dB}
\DeclareSIUnit{\belmilliwatt}{Bm}
\DeclareSIUnit{\bel}{B}
\DeclareSIUnit{\bitpersecond}{bps}
\DeclareSIUnit{\samplepersecond}{Sps}
\DeclareSIUnit{\nothing}{\relax}

\usepackage{pifont}

\makeatletter
\providecommand*{\AC@hyperref}[2]{#2}
\makeatother

\makeatletter
\newcommand{\linebreakand}{%
  \end{@IEEEauthorhalign}
  \hfill\mbox{}\par
  \mbox{}\hfill\begin{@IEEEauthorhalign}
}
\makeatother

\makeatletter
\hypersetup{
    draft=true
}
\renewcommand{\href}[2]{#2}
\renewcommand{\url}[1]{\nolinkurl{#1}}
\makeatother

\begin{acronym}
    \acro{A-TDOA}{asynchronous \ac{TDOA}}
    \acro{AC}{Alternating Current}
    \acro{ADC}{Analog to Digital Converter}
    \acro{ADS-TWR}{alternative \acl{DS-TWR}}
    \acro{AI}{Artificial Intelligence}
    \acro{AP-TWR}{active-passive \ac{TWR}}
    \acro{AR}{Augmented Reality}
    \acro{ASK}{Amplitude Shift Keying}
    \acro{AUV}{Autonomous Underwater Vehicles}
    \acro{AUV}{Autonomous Underwater Vehicle}
    \acro{AoA}{Angle of Arrival}
    \acro{BAN}{Body Area Network}
    \acro{BC-EKF}{Baseline Constraint Extended Kalman Filter}
    \acro{BLE}{Bluetooth Low Energy}
    \acro{BLE}{Bluetooth Low Energy}
    \acro{BOM}{Bill of Material}
    \acro{CC-SS-TWR}{\acl{CFO}-corrected \ac{SS-TWR}}
    \acro{CFO}{carrier frequency offset}
    \acro{CIR}{channel-impulse response}
    \acro{CSMA}{Carrier Sense Multiple Access}
    \acro{DAQ}{Data Acquisition}
    \acro{DL-TDOA}{downlink \acl{TDOA}}
    \acro{DS-TWR}{double-sided two-way ranging}
    \acro{ECG}{Electrocardiogram}
    \acro{EKF}{Extended Kalman Filter}
    \acro{EQS-HBC}{Electro-Quasistatic Human Body Communication}
    \acro{EQS}{Electro-Quasistatic}
    \acro{FSK}{Frequency Shift Keying}
    \acro{FSR}{Force Sensing Resistor}
    \acro{FWR}{Full-Wave Rectifier}
    \acro{GBP}{Gaind-Bandwidth Product}
    \acro{GNSS}{Global Navigation Satellite System}
    \acro{GPIO}{General Purpose Input/Output}
    \acro{GUS}{global \ac{UWB} system}
    \acro{HBC}{Human Body Communication}
    \acro{HCI}{Human-Computer Interaction}
    \acro{HMI}{Human-Machine Interaction}
    \acro{IBPT}{Intra-Body Power Transfer}
    \acro{ICNIRP}{International Commission on Non-Ionizing Radiation Protection} 
    \acro{IC}{Integrated Circuit}
    \acro{IIR}{Infinite Impulse Response}
    \acro{IMU}{Inertial Measurement Unit}
    \acro{IoB}{Internet of Bodies}
    \acro{IoT}{Internet of Things}
    \acro{IoT}{Internet of Things}
    \acro{IoUT}{Internet of Underwater Things}
    \acro{KB}{Kilobyte}
    \acro{LoRaWAN}{Long Range Wide Area Network}
    \acro{LoRaWAN}{Long Range Wide Area Network}
    \acro{LoRa}{Long Range}
    \acro{LoS}{Line-of-Sight}
    \acro{LiPo}{Lithium-Polymer}
    \acro{MCU}{Microcontroller}
    \acro{ML}{Machine Learning}
    \acro{ML}{Machine Learning}
    \acro{NB}{Narrowband Communication}
    \acro{NFC}{near Field Communication}
    \acro{NVCR}{Negative Voltage Converter Rectifier}
    \acro{NVC}{Negative Voltage Converter}
    \acro{Nb-IoT}{Narrowband IoT}
    \acro{OOK}{On-Off Keying}
    \acro{PAN}{Personal Area Network}
    \acro{PCB}{Printed Circuit Board}
    \acro{PCE}{power Conversion Efficiency}
    \acro{PMIC}{Power Management IC}
    \acro{POM}{Polyoxymethylene}
    \acro{PULP}{Parallel Ultra-Low Power}
    \acro{PZT}{Lead Zirconium Titanate}
    \acro{QoS}{Quality of Service}
    \acro{RFID}{Radio Frequency Identification}
    \acro{RF}{Radio Frequency}
    \acro{RMSE}{root mean square error}
    \acro{RSSI}{Received Signal Strength Indicator}
    \acro{RSS}{Received Signal Strength}
    \acro{RTLS}{real-time locating system}
    \acro{RTOS}{Real-Time Operating System}
    \acro{RTT}{round-trip time}
    \acro{SF}{Spreading Factor}
    \acro{SS-TWR}{single-sided two-way ranging}
    \acro{SiP}{System in Package}
    \acro{SoC}{System on Chip}
    \acro{SoTA}{State-of-The-Art}
    \acro{SpO2}{Oxigen Saturation}
    \acro{SpO2}{Oxigen Saturation}
    \acro{TCDM}{Tightly Coupled Data Memory}
    \acro{TDMA}{time-division multiple-access}
    \acro{TDOA}{time difference of arrival}
    \acro{TIA}{Transimpedance Amplifier}
    \acro{TWR}{two-way ranging}
    \acro{ToF}{Time of Flight}
    \acro{UAC}{Underwater Acoustic Channel}
    \acro{UUID}{Universal Unique Identifier}
    \acro{UL-TDOA}{uplink \acl{TDOA}}
    \acro{UWB}{Ultra-Wideband}
    \acro{UWB}{Ultra-Wideband}
    \acro{UWN}{Underwater Wireless Network}
    \acro{UWSN}{Underwater Wireless Sensor Node}
    \acro{VR}{Virtual Reality}
    \acro{WBAN}{Wireless Body Area Network}
    \acro{WBAN}{Wirelss Body Area Network}
    \acro{WLAN}{Wireless Local Area Network}
    \acro{WPAN}{Wireless Personal Area Network}
    \acro{WPT}{Wireless Power Transfer}
    \acro{WP}{Work Package}
    \acro{nLoS}[NLOS]{non-Line-of-Sight}
    \acro{3D}{three-dimensional}
    \acro{2D}{two-dimensional}
    \acro{KPI}{key performance indicator}
    \acro{RTK}{Real-Time Kinematic}
    \acro{VIO}{Visual-Inertial odometry}
\end{acronym}

\usepackage{fancyhdr}                         

\fancypagestyle{firstpage}{     
  \fancyhf{}
  \chead{\textcolor{gray}{This article has been accepted for publication in the flagship conference of
the IEEE International Instrumentation and Measurement Technology Conference(I2MTC).}}
  \fancyfoot[C]{\small{\textcolor{gray}{~\copyright~ 2026 IEEE.  Personal use of this material is permitted.  Permission from IEEE must be obtained for all other uses, in any current or future media, including reprinting/republishing this material for advertising or promotional purposes, creating new collective works, for resale or redistribution to servers or lists, or reuse of any copyrighted component of this work in other works.}}}
}

\begin{document}
\title{Towards a robust \& scalable UWB-GNSS fused localization setup with low-power global localization capabilities\\}


\author{\IEEEauthorblockN{1\textsuperscript{st} Victor Luder}
\IEEEauthorblockA{\textit{PBL-DITET} \\
\textit{ETH Zurich}\\
Zurich, Switzerland \\
victor.luder@pbl.ee.ethz.ch}
\vspace{-1.0cm}
\and
\IEEEauthorblockN{2\textsuperscript{nd} Florian Deuber}
\IEEEauthorblockA{\textit{DITET} \\
\textit{ETH Zurich}\\
Zurich, Switzerland \\
fdeuber@ethz.ch}
\vspace{-1.0cm}
\and
\IEEEauthorblockN{3\textsuperscript{rd} Michele Magno}
\IEEEauthorblockA{\textit{PBL-DITET} \\
\textit{ETH Zurich}\\
Zurich, Switzerland \\
michele.magno@pbl.ee.ethz.ch}
\vspace{-1.0cm}
} 
\maketitle
\thispagestyle{firstpage}
\begin{abstract}
Over the past years, \ac{GNSS} have served as the primary solution for outdoor localization scenarios, while a wide range of indoor localization techniques have been explored, including \ac{RSSI}-based \ac{BLE} and Wi-Fi fingerprinting and triangulation. However, \ac{UWB}-based methods have emerged as the most promising solutions for indoor applications, featuring \ac{AoA}, \ac{TDOA}, and \ac{TWR} algorithms. To further improve the performance, recent research has shifted from localization protocol exploration towards sensor fusion algorithms, combining multiple localization methods to improve accuracy, robustness, and application versatility.

This paper presents a localization system fusing highly-accurate \ac{UWB} inter-anchor measurements with global \ac{GNSS} positioning, enabling precise and continuous indoor-outdoor localization. The proposed system achieves a $\mathbf{ 34.9\mskip3mu}$\% improvement in real-world \ac{GNSS} localization accuracy and a $\mathbf{ 75.1\mskip3mu}$\% improvement in simulation, compared to \ac{GNSS}-only localization. Furthermore, the total power consumption across all anchors is reduced by $\mathbf{49.5\mskip3mu}$\%, with an average per-anchor consumption as low as $\mathbf{40\mskip3mu}$mW in a six-anchor setup. This results in a robust and energy-aware localization system that mitigates the high noise levels of low-cost \ac{GNSS} modules, while remaining simple to deploy, battery-powered, and capable of global localization for a wide range of applications.
\end{abstract}

\acresetall

\vspace{0.0 cm}
\section{Introduction}
In the past two decades, there has been significant progress in the emergence and refinement of various localization systems for a wide range of applications~\cite{Aziz_2025}. These include scenarios with limited energy availability over extended periods of time~\cite{Mayer_2024}, animal monitoring~\cite{Luder_2025}, and, with the advent of \ac{GNSS}, numerous outdoor applications~\cite{Cho_2024, Thepsit_2024}.
For reliable indoor localization, several technologies have been employed. \ac{BLE} and Wi-Fi-based \ac{RSSI} triangulation~\cite{Gagnon_2023} or fingerprinting approaches~\cite{Alvarez_2025, Mousaei_2025, Cortesi_2023} offer limited accuracy but require minimal setup cost since they can leverage existing infrastructure. In contrast, \ac{UWB} has emerged as a highly accurate anchor-based localization technology~\cite{Mohanty_2021}, particularly in industrial applications~\cite{Martinelli_2019}. However, it typically requires more extensive infrastructure with fixed anchors~\cite{Zheng_2023}. 

While research has made tremendous progress in exploring and optimizing these individual localization approaches, recent research efforts focus on implementing different algorithmic methods and exploring various fusing approaches. Examples are, for instance animal-inspired localization algorithms illustrated by Sheikder and colleagues~\cite{Sheikder_2025}. Recent developments have increasingly focused on combining multiple sensor inputs to exploit synergistic effects of sensors and algorithms, which may improve accuracy, robustness, scalability and versatility~\cite{Lin_2025, Zhang_2025, Queralta_2020}. Prominent examples include odometry techniques that fuse \ac{IMU} and visual sensor inputs~\cite{Yan_2025, Hu_2023} to achieve more robust localization for drones and autonomous vehicles~\cite{Kuehne_2025}. Likewise, Bluetooth and Wi-Fi localization systems have been enhanced by integrating additional data sources, such as \ac{IMU} measurements~\cite{Liu_2025}. With the rising popularity of \ac{UWB}, this technology has also been leveraged to enhance robustness and accuracy~\cite{Hashim_2024, Zhou_2024}.

A particularly promising direction consists in fusing \ac{UWB} and \ac{GNSS}, leveraging the global coverage of \ac{GNSS} for outdoor scenarios and the centimeter-level accuracy and resilience to multi-path effects of \ac{UWB} for indoor or cluttered environments. This hybrid approach enables seamless indoor–outdoor transitions and continuous, robust localization, addressing the intrinsic limitations of using either technology in isolation, as described by Luo \textit{et al.}~\cite{Luo_2024}.

This paper presents a hardware-software fusion approach that combines \ac{UWB} and \ac{GNSS} for an outdoor, anchor-based localization setup designed for high-accuracy, multi-rover applications in semi-permanent deployments where localization over an extended period of time is required. The proposed system leverages the centimeter-level accurate \ac{UWB} measurements for reliable inter-anchor and tag localization, benefiting from its low power requirements~\cite{Mayer_2024}, while incorporating less accurate but globally referenced \ac{GNSS} measurements from the low-cost, low-power \textit{ublox MAX M10} module, featuring an accuracy of \qty{1.5}{\meter} and a power consumption of \qty{25}{\milli\watt} ~\cite{ublox_2025}. Both simulation and real-world deployment verify that this fusion approach yields improved global localization accuracy compared to \ac{GNSS}-only solutions, while maintaining centimeter-level local accuracy for \ac{UWB}-based inter-anchor positioning and reducing electronics costs along with overall power consumption while the setup is scalable in number of anchors as well as tags.

In summary, this paper presents:
\begin{itemize}
\item A fusion algorithm combining \ac{UWB} and \ac{GNSS} that achieves accurate local inter-anchor 2D average localization of \qty{14}{\centi\meter}~\cite{Luder_2025} and  improves position accuracy by \qty{75.1}{\percent} in simulation and \qty{34.9}{\percent} in real-world tests compared to \ac{GNSS}-only localization.
\item A reduction in power consumption by \qty{49.5}{\percent} for a six-anchor fusion setup compared to a configuration where all anchors are equipped with \ac{GNSS} modules, enabling battery-powered, semi-permanent localization applications.
\item \ac{UWB}-only anchors achieving a power consumption of just \qty{0.832}{\milli\watt}, while \ac{GNSS}-enabled anchors consume \qty{81.0}{\milli\watt}.
\item The development of customized low-power electronics for \ac{UWB} and \ac{GNSS} data acquisition, with validation through both simulation and real-world deployment of six anchors in the field.
\end{itemize}
\section{Related Work}\label{related_work}

\begin{table*}[htpb!]
\centering
\caption{Comparison of state-of-the-art \ac{UWB} sensor fusion localization schemes.}
\label{tab:rel-works}
\vspace{-0.3cm}
\renewcommand{\arraystretch}{1.3}

\resizebox{\textwidth}{!}{
\begin{tabular}{@{}p{2.2cm}p{3cm}p{3cm}p{3cm}p{3cm}p{3cm}p{3cm}@{}}
\toprule
 & \textsc{Villien et al.}~\cite{Villien_2023} &
 \textsc{Tommingas et al.}~\cite{Tommingas_2025} &
 \textsc{Yan et al.}~\cite{Yan_2024} &
 \textsc{Luo et al.}~\cite{Luo_2024} &
 \textbf{This work} \\
\midrule
Year &
2023 &
2025 &
2024 &
2024 &
2025 \\
Application &
Improved localization in \ac{GNSS}-restricted areas (tunnels) &
Seamless combination of indoor and outdoor localization &
Improved indoor-outdoor, cross-region localization and control of observation outliers &
Positioning between buildings in mixed scenes &
Improved global localization in outdoor environments on power-constrained platforms \\
Sensors &
\ac{UWB}, \ac{GNSS}, \ac{IMU} &
\ac{UWB}, \ac{GNSS} &
\ac{UWB}, \ac{GNSS} &
\ac{UWB}, \ac{GNSS}, \ac{IMU} &
\ac{UWB}, \ac{GNSS} \\
Method &
Fuse \ac{UWB} beacons of known location with \ac{GNSS} and \ac{IMU} &
Machine learning algorithm for improved indoor-outdoor transition zone localization &
Variance component estimation to fuse \ac{UWB} anchor localization with \ac{GNSS} &
Non-linear optimization localization, fusing \ac{GNSS}, \ac{IMU} and \ac{UWB} measurements &
Optimized localization algorithm with \ac{GNSS} and \ac{UWB} measurements \\
Power constraints &
No power constraints considered &
No power constraints considered &
No power constraints considered &
No power constraints considered &
Power-constrained platform \\
Accuracy &
\qty{40}{\centi\meter}  &
\qty{50}{\centi\meter}  &
\qty{62}{\centi\meter}  &
\qty{15}{\centi\meter}  &
\qty{55}{\centi\meter}/\qty{110}{\centi\meter} \\
\bottomrule
\end{tabular}
}
\end{table*}

When it comes to sensor fusion localization approaches, \ac{VIO} methods have been explored in various scenarios for some years such as drone localization, as presented by Kühne \textit{et al.}~\cite{Kuehne_2025}. These approaches have demonstrated great potential, achieving localization accuracies in the range of \qtyrange{50}{100}{\centi\meter}. However, the requirement for high-frame-rate cameras, necessary to mitigate issues such as motion blur, significantly reduces power efficiency~\cite{Peidong_2021}. Furthermore, scalability and portability are limited, as each rover requires a complete and power-intensive hardware setup.

To address scalability and energy efficiency, low-power localization systems based on Bluetooth and Wi-Fi have been investigated. While these solutions offer lower power consumption, their achievable accuracy remains limited in a range of \qtyrange{0.7}{2.3}{\meter}~\cite{Zamzam_2021}.

Recently, the combination of \ac{UWB} and \ac{GNSS} technology has gained increasing attention, with several studies reporting improved localization performance for specific applications. For example, recent work demonstrated the integration of \ac{GNSS} and \ac{UWB}, to enable vehicle to vehicle communication and improved localization of clusters of rovers~\cite{Zhuang_2021}. 
Additionally, research by Tommingas \textit{et al.} as well as Yan and colleagues~\cite{Tommingas_2025, Yan_2024} successfully fused traditional indoor \ac{UWB}-based localization, where \ac{GNSS} signals are unavailable, with outdoor \ac{GNSS}-based positioning, creating a seamless transition between indoor and outdoor environments. 

Other fusion approaches have shown how \ac{GNSS} can be integrated with \ac{UWB} and \ac{IMU} data, particularly by combining energy-intensive but highly accurate \ac{GNSS} \ac{RTK} systems for rover tracking in environments such as tunnels where \ac{GNSS} reception is obstructed~\cite{Villien_2023}. Qi and colleagues even extended this approach with visual sensors~\cite{Qi_2025}. An overview of related work in this particular domain is presented in Table~\ref{tab:rel-works}.

The reviewed approaches can be broadly divided into two categories: those employing machine learning techniques~\cite{Tommingas_2025} and those based on more classical optimization strategies such as minimizing signal variance and composition errors~\cite{Yan_2024, Qi_2025}. However, existing work often overlook the high power consumption of \ac{GNSS} modules, such as the \textit{ublox} series~\cite{ublox_2025}, which typically operate at power levels around \qty{25}{\milli\watt} or higher for more accurate \ac{RTK} versions.

As summarized in Table~\ref{tab:rel-works}, the contribution of this work lies in the specific improvement of the accuracy of low-cost, low-power \ac{GNSS} modules to achieve sub-meter precision while maintaining a minimal total system power consumption. These design constraints enable scalable, battery-powered global localization across multiple anchors and rovers, with the aim to have accurate tracking in a semi-permanent outdoor setup.
\section{System Overview}\label{system_overview}
The proposed system, illustrated in~\cref{fig:data_path}, consists of custom anchor hardware, also usable for the tags, together with firmware for data collection and sensor processing, and a supporting localization pipeline. In the first stage, the anchors estimate their mutual distances using \ac{UWB}. If equipped with a \ac{GNSS} module, they also record their global positions. All collected data is then transmitted to a centralized unit. This is necessary because the pipeline depends on data from all the anchors. Once received, the data is fused to estimate the anchor positions by combining \ac{GNSS} measurements with \ac{UWB} ranging information.

\begin{figure}[htpb!]
    \vspace{-0.1cm}
    \centering
    \includegraphics[width=0.9\linewidth]{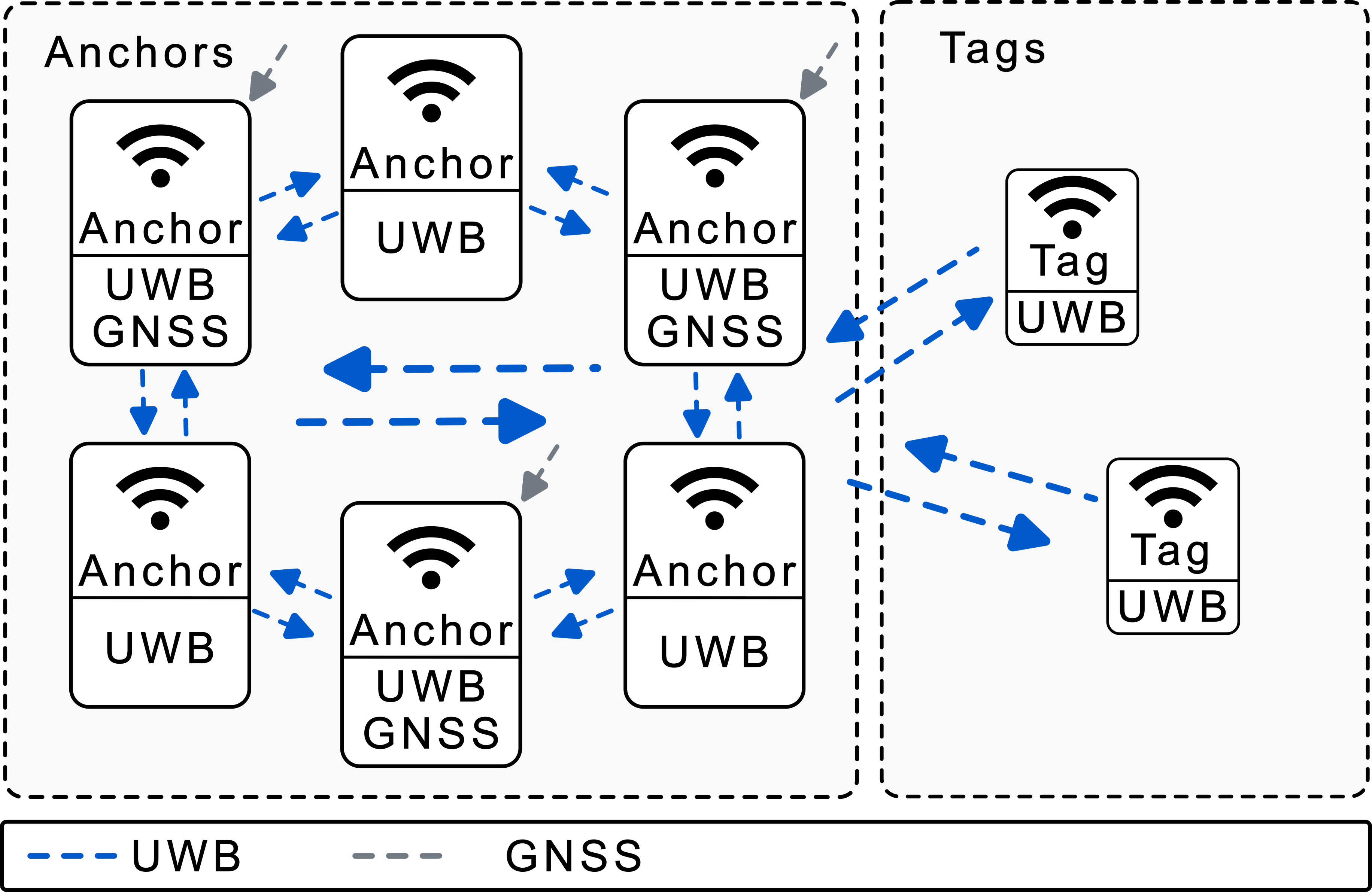}
    \vspace{-2mm}
    \caption{System setup indicating capabilities \ac{UWB} and \ac{GNSS} of anchors localization scheme of inter-anchor localization through \ac{UWB} as well as localization of tags/rovers through \ac{UWB}.}
    \label{fig:data_path}
    \vspace{-0.45cm}
\end{figure}

\subsection{Hardware}
\label{hardware}
The hardware is built around the \textsc{ISP4520} \ac{SiP}, which integrates an \textsc{nRF52832} \ac{MCU}. The module is capable of LoRaWAN data transmission via an \textsc{SX126x} \ac{LoRa} transceiver and includes an onboard antenna. This makes the module well suited for a distributed anchor setup, as it is presented in this paper, where we need to collect the data at a centralized location to run the processing pipeline. LoRaWAN allows low-power data transmission over a wide area without requiring additional infrastructure. To acquire \ac{GNSS} data with minimal power consumption and at low-cost, the \textit{u-blox} \textsc{MAX M10S} module is used, requiring only \qty{25}{\milli\watt} of power~\cite{ublox_2025}. \ac{UWB} communication is provided by the \textsc{DWM3000} module from \textit{Qorvo}. 
Power management for both the \qty{3.3}{\volt} and \qty{1.8}{\volt} domains is handled by the \textsc{nPM1300} \ac{PMIC}. It enables continuous \qty{1.8}{\volt} supply to the \ac{MCU}, while the \ac{GNSS} and \ac{UWB} modules, operating on different voltage domains, can be fully powered down via load switches to achieve lowest power consumption. Additionally, the \textsc{nPM1300} provides integrated battery-management capabilities, facilitating a fully battery-powered localization setup.

\begin{figure}[htpb!]
    \vspace{-0.3cm}
    \centering
    \includegraphics[width=\linewidth]{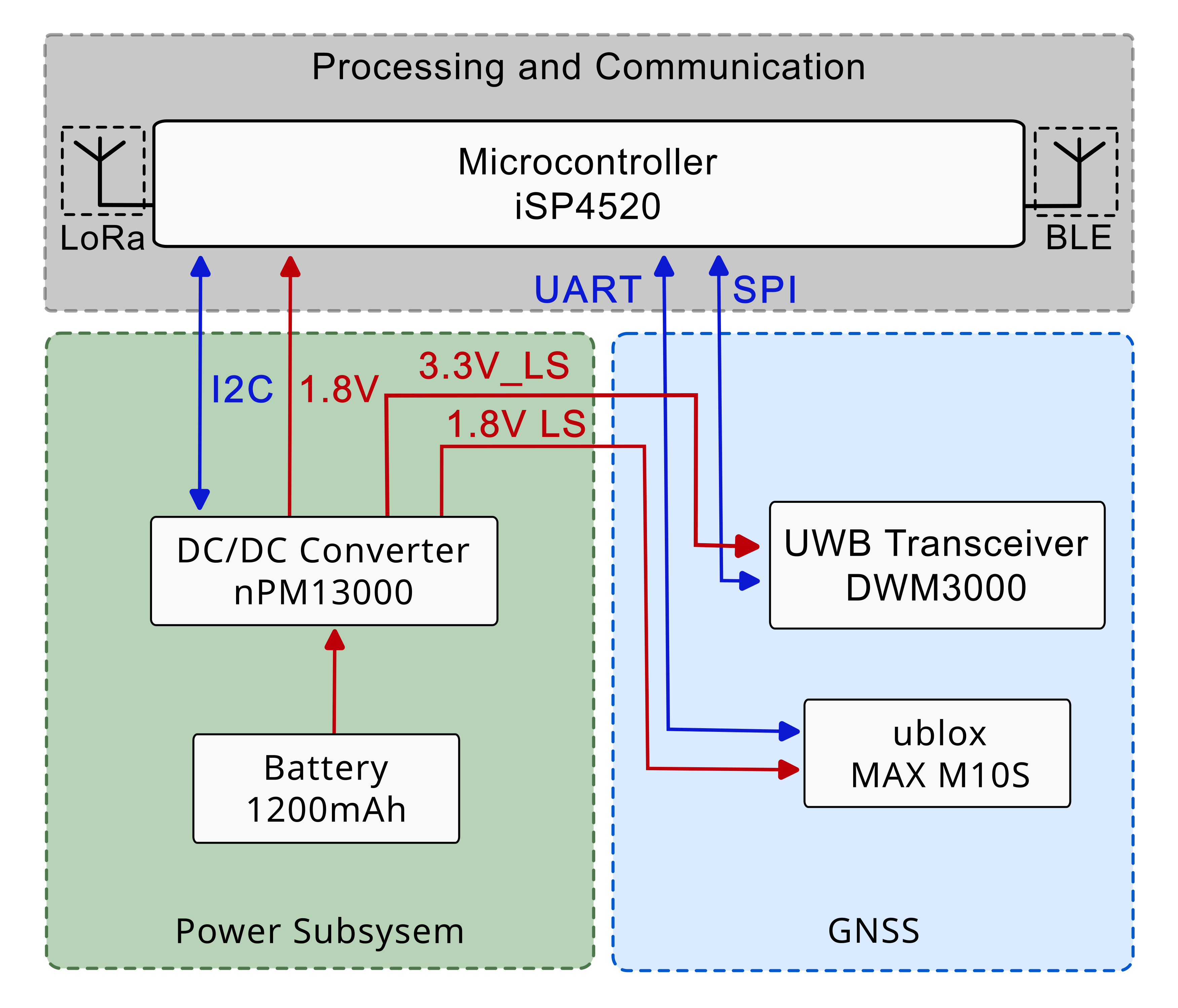}
    \vspace{-6mm}
    \caption{The hardware setup includes a \ac{UWB} transceiver, \ac{GNSS} module and a power management subsystem. The \ac{PMIC} supplies \qty{1.8}{\volt} and \qty{3.3}{\volt}, both voltages controlled by a load switch (LS). Nevertheless, the \textsc{ISP4520} provides integrated \ac{LoRa} as well as \textsc{Bluetooth} antenna for communication.}
    \label{fig:hardware_setup}
    \vspace{-0.25cm}
\end{figure}

\begin{figure}[htpb!]
    \vspace{0.1cm}
    \centering
    \includegraphics[width=0.6\linewidth]{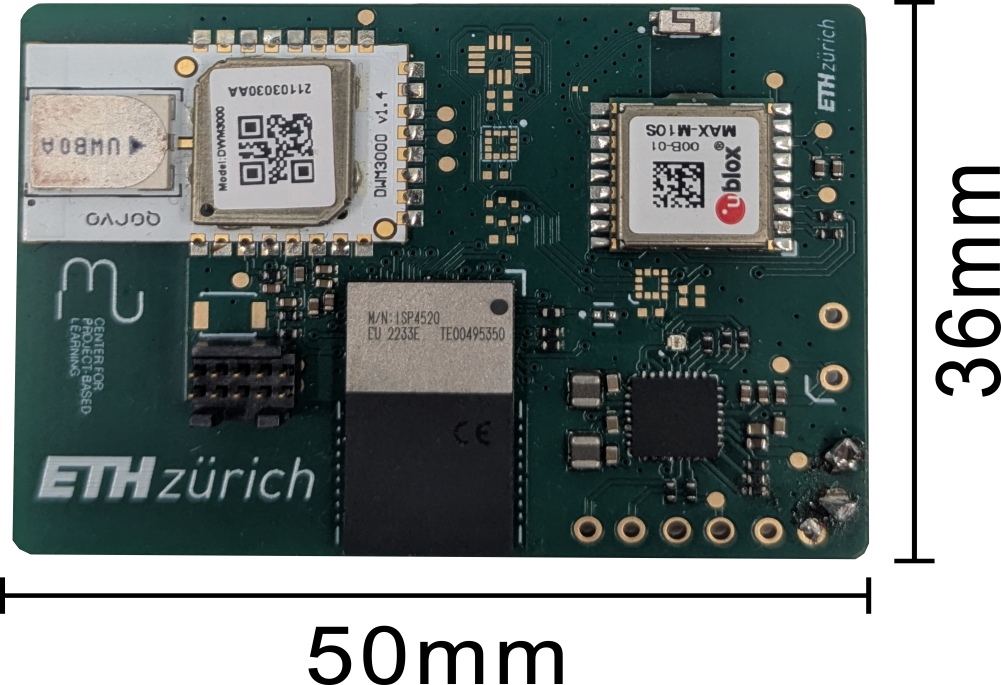}
    \vspace{-2mm}
    \caption{Customized electronics with a size of \qty{5}{\centi\meter} x \qty{3.6}{\centi\meter}.}
    \label{fig:data_path}
    \vspace{-0.25cm}
\end{figure}

\subsection{Localization Pipeline}\label{localization}
The pipeline can be divided into several stages. In the first stage, each anchor collects its own \ac{UWB} and \ac{GNSS} measurements. The raw data is then transmitted to a central server, where the final localization pipeline is executed. Centralized processing is required because the localization relies on the combined information from all anchors. The detailed localization pipeline is outlined as follows:

\begin{enumerate}
\item All anchors and tags are equipped with a \ac{UWB} transceiver. In the first step, each anchor performs \ac{UWB} ranging to every other anchor using the \ac{SS-TWR} protocol. To avoid packet collisions, anchors and tags initiate ranging sequentially in ascending order of their IDs. Each inter-anchor distance is measured repeatedly, up to 100 times, so that the processing algorithm in Step~3 can produce more stable estimates.

\item The subset of anchors equipped with a \ac{GNSS} module also record their \ac{GNSS} positions. Because these measurements have relatively high uncertainty, each anchor collects 60 samples, which are subsequently processed in Step~3.

\item A Kalman filter is applied to both the \ac{UWB} and \ac{GNSS} measurements to smooth the data and remove outliers. This produces more reliable and consistent measurement inputs for the localization algorithm.

\item In a next step, inter-anchor localization is performed based on the filtered \ac{UWB} measurements. The coordinates \(\mathbf{X_i} \) and \(\mathbf{X_j} \)
are estimated by minimizing the error defined in Formula~\ref{eq:least_squares}. This yields a local coordinate system in which the anchors are positioned relative to one another while minimizing the distance-measurement error.
    
    \vspace{-0.25cm}
    \begin{equation}
    \mathbf \min_{} \sum_{i<j} \left( \|\mathbf{X}_i - \mathbf{X}_j\| - D_{ij} \right)^2
    \label{eq:least_squares}
    \end{equation}
    \vspace{-0.25cm}

where:
\begin{itemize}
    \item \( \|\mathbf{X}_i - \mathbf{X}_j\| \) is the distance between the position of anchor i and anchor j where \(\mathbf{X}_i\) and \(\mathbf{X}_j\) are the local coordinates.
    \item \( D_{ij} \) is the distance measurement matrix of all anchors.
\end{itemize}

\item In the next step, the goal is to use the relative \ac{UWB}-based anchor positions to estimate their optimal global coordinates. This is done by finding the transformation that best aligns the local anchor layout with the \ac{GNSS} measurements available for a subset of anchors. This is described in Formula~\ref{eq:uwb_gnss_fusion}, the optimal rotation $R(\theta)$, scale $s$, and translation $t$ are determined to minimize the total error with respect to the \ac{GNSS} positions $Y_{GNSS}$. This procedure aligns the relative anchor configuration obtained in Step~4 with the global \ac{GNSS} frame while preserving the previously estimated inter-anchor distances.

 \vspace{-0.25cm}
\begin{equation}
\begin{split}
\min_{\theta, s, t} \;
&\underbrace{\sum_{i} 
\left\| s R(\theta) X_{i} + t - Y_{\text{GNSS},i} \right\|^2}_{\text{UWB localization shape alignment}} \\
\end{split}
\label{eq:uwb_gnss_fusion}
\end{equation}
\vspace{-0.45cm}

 where 
 
\begin{itemize}
    \item $X = [X_1, \ldots, X_N]^T$: Estimated anchor positions in the local anchor coordinate.
    \item Transformation parameters $(t_x, t_y, s)$ with $t_x$ and $t_y$ as the translation in x and y direction and $s$ as a scaling factor.
    \item $R(\theta) = 
    \begin{bmatrix}
        \cos\theta & -\sin\theta \\
        \sin\theta & \cos\theta
    \end{bmatrix}$: Is the previously found rotation matrix to align the local anchor coordinates to the \ac{GNSS} coordinates.
\end{itemize}

\item
In the final step, the goal is to refine the previously estimated anchor positions 
$P_i$ (formerly denoted as $X_i$) for each anchor 
$i$. In this optimization stage, adjustments to the inter-anchor distances derived in Step~4 are permitted. However, such deviations are penalized by the weighting factor $\lambda_{\text{UWB}}$, as defined in Formula~\ref{eq:uwb_gnss_fusion_optimized}. This ensures that the solution remains consistent with both the \ac{GNSS} information and the original \ac{UWB}-based relative geometry.

\vspace{-0.45cm}
\begin{equation}
\begin{split}
\min_{P} (\;
&\underbrace{
\left\| P - sX_{\text{UWB}}R(\theta) +1t^T \right\|^2}_{\text{UWB shape alignment}} \\
&+ \lambda_{\text{UWB}} 
\underbrace{
\sum_{i < j} \left( \| p_i - p_j \| - D_{ij} \right)^2)
}_{\text{UWB distance fidelity}}
\end{split}
\label{eq:uwb_gnss_fusion_optimized}
\end{equation}

\begin{itemize}
    \item $P$: Is the estimated anchor position in the global coordinate system.
     \item $p_i$: Is the estimated anchor position of anchor i in the global coordinate system.
    \item $X_{\text{UWB}}$: Anchor position, determined by \ac{UWB} measurements.
    \item $\lambda_{\text{UWB}}$: Penalty factor on the changing of the initially determined \ac{UWB} inter anchor distances.
    \item \( D_{ij} \): The distances between the anchors, based on the initial anchor localization with only \ac{UWB} measurement.
\end{itemize}

    \end{enumerate}

These steps~1 to ~6 of the data collection and localization are required during the initial anchor setup to determine the initial positions. After this initialization phase, anchor self-localization can be performed at lower-frequency intervals, allowing the system to detect changes in the anchor placement. In contrast, tags can be tracked at a much higher rate, since their localization is time-sensitive and directly determines the achievable tracking resolution.

\section{Experimental Results}\label{characterization}
The proposed system was first validated through simulation, and then deployed and evaluated on the actual hardware, where it was tested under real-world conditions using the components described in Section \ref{hardware}.

\subsection{Simulation Validation}
To perform the simulation, it is required to generate synthetic measurement data for both the \ac{UWB} inter-anchor distances and the \ac{GNSS} positions. In the first step, the anchors were placed in a 2D coordinate space, and the pairwise distances between them were computed. A Gaussian noise with a standard deviation of \qty{14}{\centi\meter}, representing the expected \ac{UWB} accuracy~\cite{Luder_2025}, was added to each distance measurement. Similarly, simulated \ac{GNSS} positions were generated by adding noise with a standard deviation of \qty{1.5}{\meter}, corresponding to the accuracy specification of the \ac{GNSS} module~\cite{ublox_2025}.

Following this procedure, 100 \ac{UWB} ranging measurements were generated for each anchor pair, and 60 \ac{GNSS} localization cycles were created for each anchor equipped with \ac{GNSS}. Since the anchor positions were set explicitly, the exact ground-truth configuration was known for evaluation.

\begin{figure}[htpb!]
        \vspace{-0.2cm}
    \centering
    \includegraphics[width=1.0\linewidth]{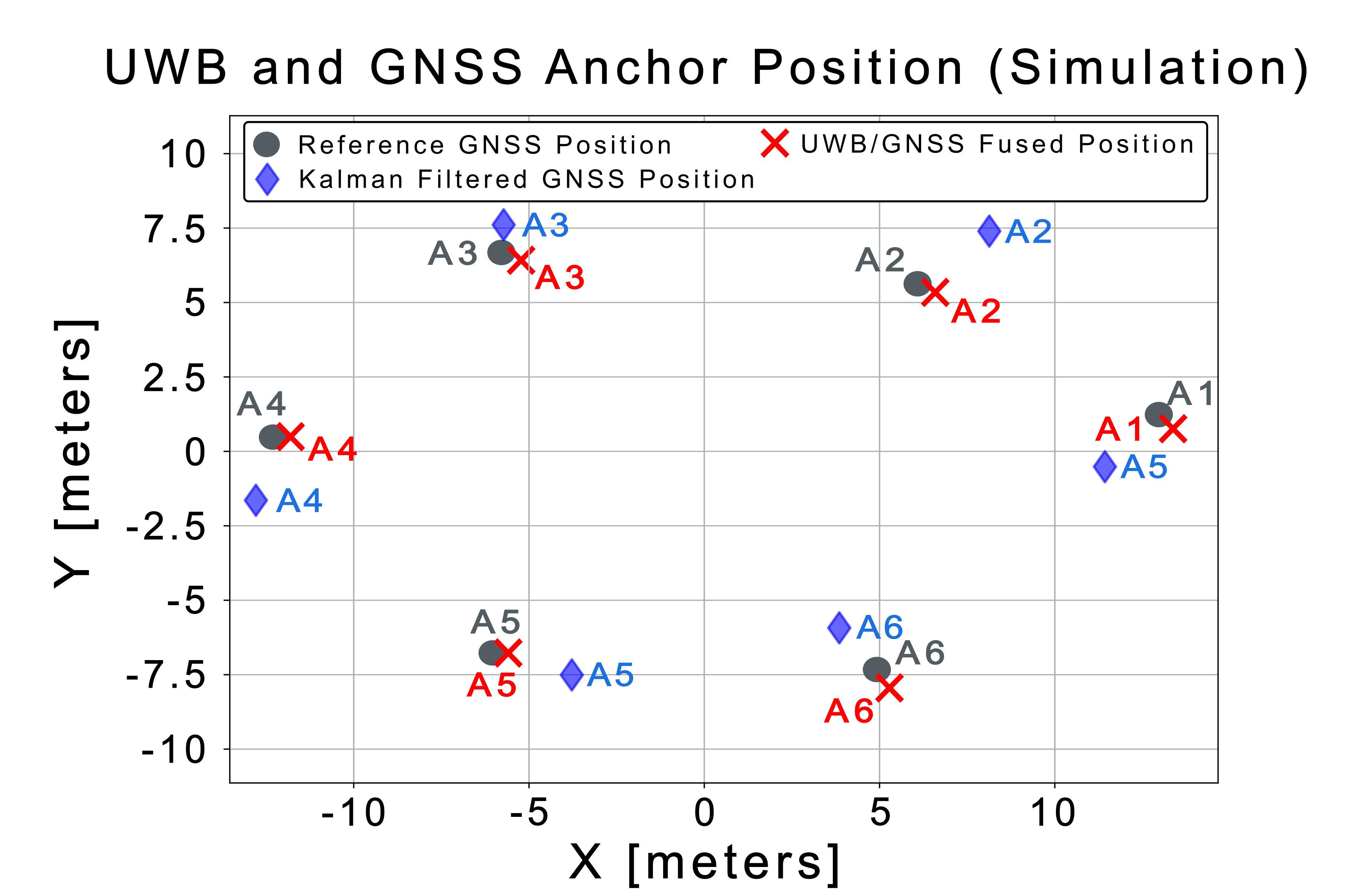}
        \vspace{-0.3cm}
    \caption{Overview of the simulation result, comparing ground truth \ac{GNSS} position, \ac{GNSS} measurement Kalman filtered position and \ac{UWB}/\ac{GNSS}-fusion estimated position.}
    \label{fig:results_simulated}
        \vspace{0cm}
\end{figure}

The simulation results show clear benefits from the sensor-fusion approach. In a network of six anchors, three of which were equipped with \ac{GNSS} modules, the fused method reduced the \ac{RMSE} from \qty{2.193}{\meter} (\ac{GNSS}-only) to \qty{0.547}{\meter}, improving the positioning accuracy by roughly a factor of four. The resulting anchor estimates are shown in Figure~\ref{fig:results_simulated}, where the sensor-fusion results (red) are compared against the \ac{GNSS}-only Kalman-filtered positions (blue) and the ground-truth layout (black).

\vspace{-0.25cm}
\begin{table}[b]
\renewcommand{\arraystretch}{1.3}
\centering
\caption{Simulated localization accuracy of anchors given in \unit{\meter}.}
\begin{tabular}{@{}lrr@{}}
    \toprule
    Anchor Nr. & \ac{UWB}/\ac{GNSS}-fused & \ac{GNSS}-only \\ 
    \midrule

    1 & \qty{0.668}{\meter} & \qty{1.783}{\meter} \\
    2 & \qty{0.554}{\meter} & \qty{3.181}{\meter} \\
    3 & \qty{0.630}{\meter} & \qty{1.359}{\meter} \\
    4 & \qty{0.458}{\meter} & \qty{2.268}{\meter} \\
    5 & \qty{0.355}{\meter} & \qty{2.320}{\meter} \\
    6 & \qty{0.554}{\meter} & \qty{1.781}{\meter} \\

    \midrule

    \ac{RMSE} & \qty{ 0.547}{\meter} & \qty{2.193}{\meter} \\

    \bottomrule
\end{tabular}
\end{table}

\subsection{Experimental Power Evaluation}
To evaluate the power consumption of the battery-powered anchors, the individual system states, including low-power idle mode and the active data-acquisition phases for \ac{GNSS} and \ac{UWB} measurements, were characterized using a \textsc{Power Profiler Kit II} from \textsc{Nordic Semiconductors}.

\begin{table}[b]
\renewcommand{\arraystretch}{1.3}
\centering
\caption{Power consumption of the entire system running at \qty{3.7}{\volt} for different parts of the system: anchors with \ac{GNSS} capability vs. anchors with only \ac{UWB} ranging.}
\begin{tabular}{@{}llr@{}} 
    \toprule
    & Mode & Consumption \\ 
    \midrule
    \multirow[t]{5}{*}{Anchor with GNSS \& UWB} & Active Mode & \qty{21.9}{\milli\ampere}  \\
                            & Idle Mode & \qty{11.0}{\milli\ampere}  \\
                            
    \midrule
    \multirow[t]{3}{*}{Anchor with only UWB } & Active Mode & \qty{43.66}{\milli\ampere} \\
                        & Idle Mode& \qty{11.54}{\micro\ampere} \\
    \midrule
    \multirow[t]{3}{*}{Full System} & Total Consumption & \qty{131.4}{\milli\ampere} \\
     6 GNSS anchors &  & \qty{486.18}{\milli\watt} \\
     \midrule
    \multirow[t]{3}{*}{Hybrid System} & Total Consumption & \qty{66.37}{\milli\ampere} \\
     3 GNSS \& 3 UWB only anchors &  & \qty{245.57}{\milli\watt} \\
                       
    \bottomrule
\end{tabular}
    \vspace{-0.1cm}
\end{table}

\begin{figure}[htpb!]
    \vspace{-0.1cm}
    \centering \includegraphics[width=1.0\linewidth]{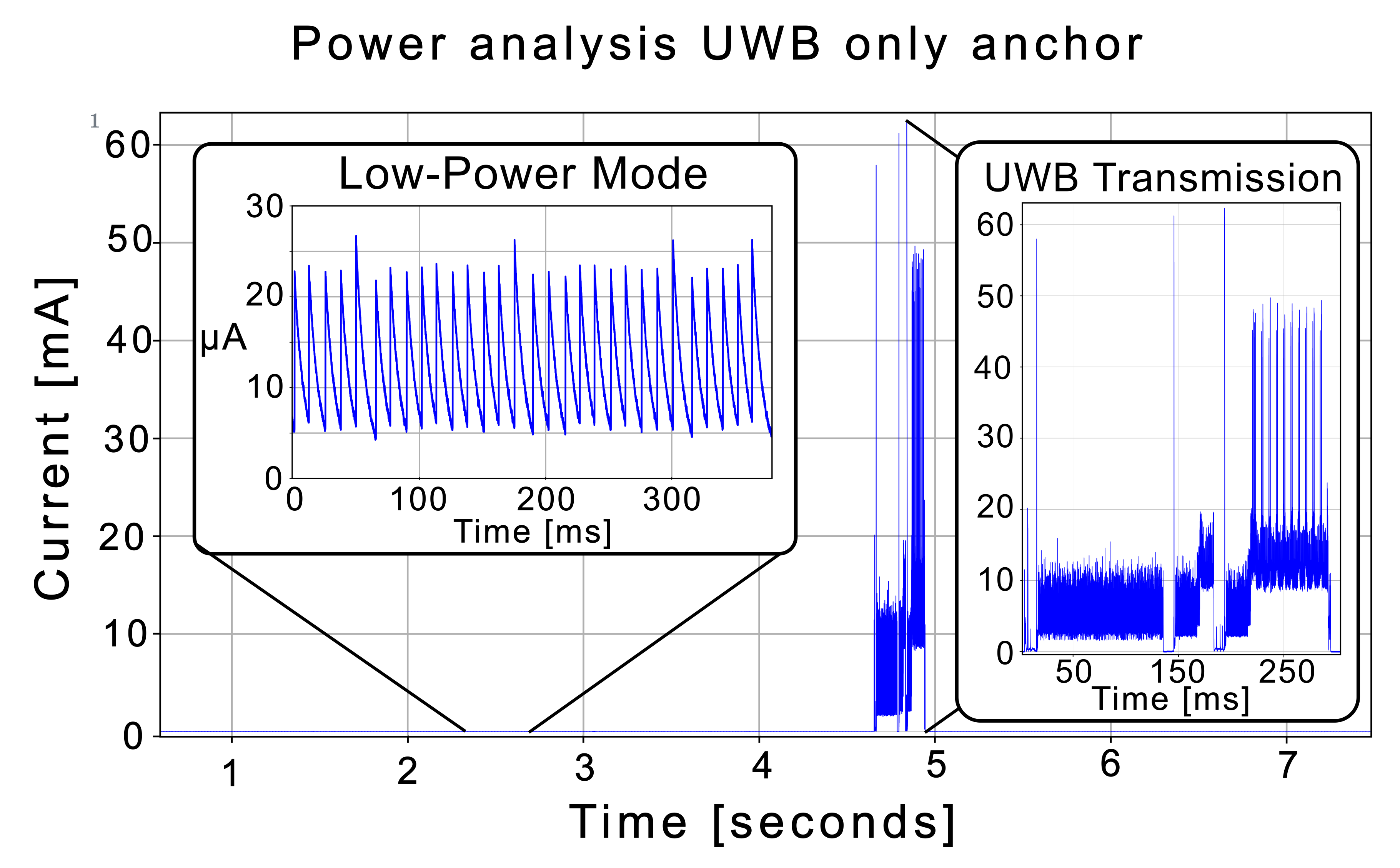}
        \vspace{-0.3cm}
    \caption{Power consumption of the \ac{UWB}-only anchor during sleep mode and active \ac{UWB} ranging.}
    \label{fig:power_tag}
        \vspace{-0.1cm}
\end{figure}

\begin{figure}[htpb!]
    \vspace{-0.2cm}
    \centering
    \includegraphics[width=1.0\linewidth]{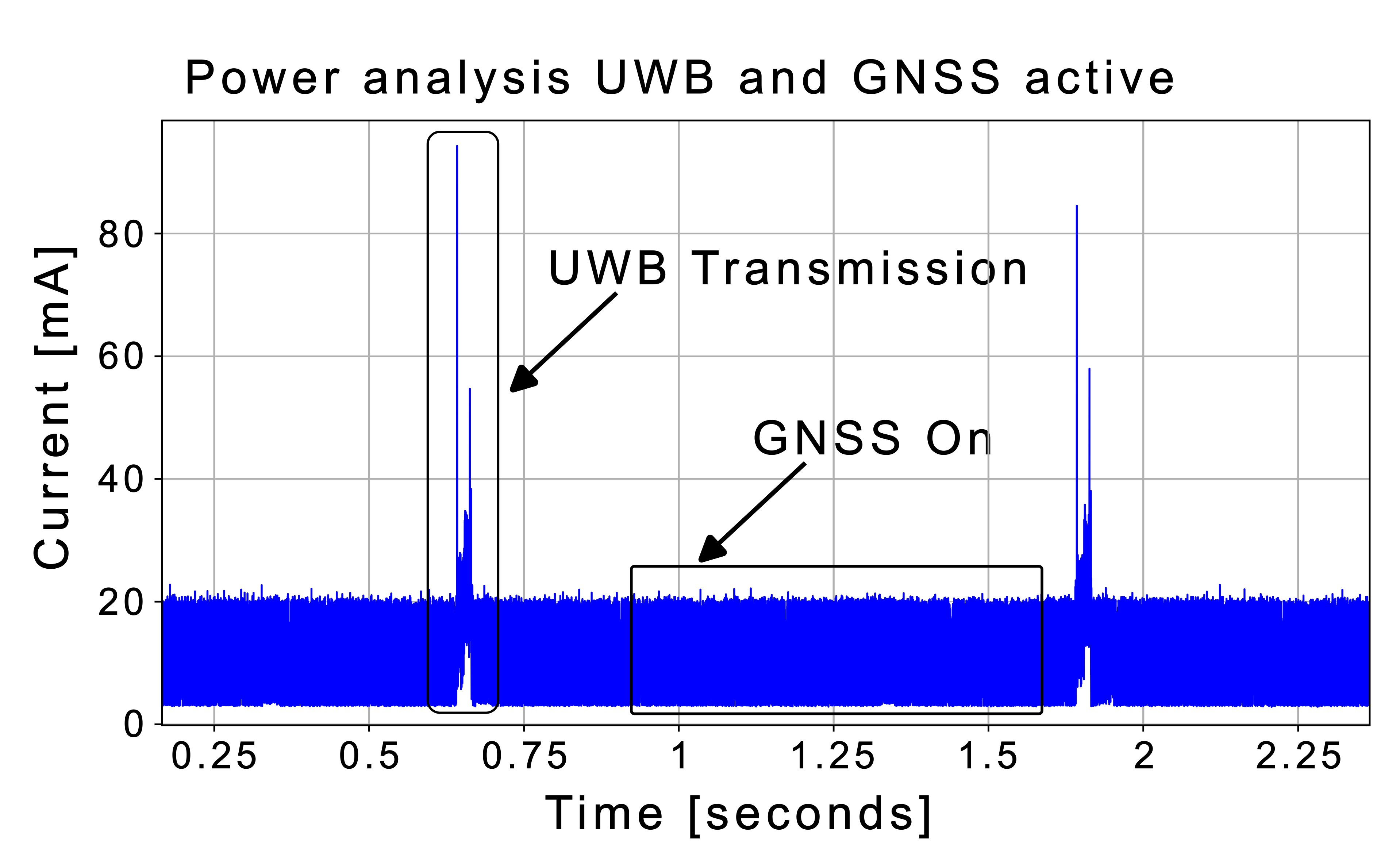}
    \vspace{-0.45cm}
    \caption{Power consumption of the \ac{GNSS} anchor when the \ac{GNSS} receiver operates in always-on mode to maintain system context for continuous satellite connection, combined with periodic \ac{UWB} ranging measurements, which are visible as current spikes.}
    \label{fig:power_anchor}
    \vspace{-0.25cm}
\end{figure}

These measurements showed an average power consumption of \qty{486.18}{\milli\watt} for a system in which all six anchors are equipped with \ac{GNSS} modules. In contrast, a hybrid system where only three of the six anchors include both a \ac{GNSS} and a \ac{UWB} module and the remaining three are only equipped with a \ac{UWB} module, consumes only \qty{245.57}{\milli\watt}. This comparison assumes a high localization rate with an update interval of \qty{2}{\second}, as illustrated in \cref{fig:power_anchor}.
The individual operating states and their corresponding current draw are shown in \cref{fig:power_anchor} and \cref{fig:power_tag}. Overall, the power evaluation highlights the substantial reduction in system-wide energy consumption and demonstrates the feasibility of transitioning to a battery-powered setup for more versatile application scenarios. 

\subsection{Field Deployment Results}\label{field_application}

Table~\ref{tab:resutls_field_deployment} summarizes the collected data from both the proposed algorithm and the \ac{GNSS}-only measurements obtained from the \ac{GNSS} module on the \ac{PCB}, compared against the reference \ac{GNSS} positions. The results indicate a clear improvement, the \ac{RMSE} of \qty{1.705}{\meter} from the anchors with available \ac{GNSS} measurements is reduced to \qty{1.109}{\meter} when applying the full sensor-fusion algorithm. This demonstrates that the proposed approach not only enhances \ac{GNSS} localization accuracy but also enables global localization for all anchors in the network, providing a foundation for integrating additional tag tracking.

\begin{figure}[htpb!]
    \centering
    \includegraphics[width=1.0\linewidth]{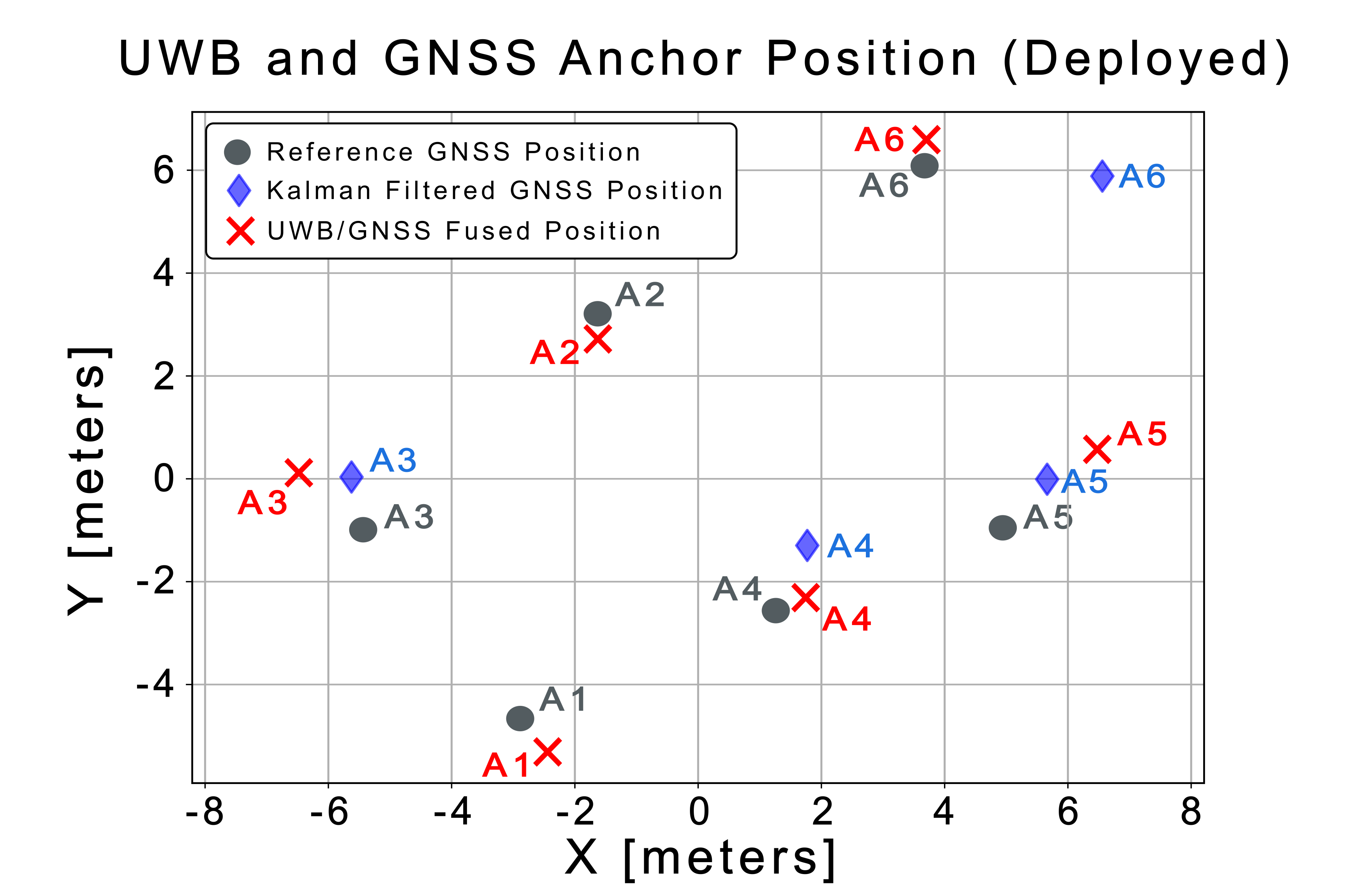}
        \vspace{-0.3cm}
    \caption{Overview of the deployment result, comparing ground truth \ac{GNSS} position, \ac{GNSS} measurement Kalman filtered position and \ac{UWB}/\ac{GNSS} fusion estimated position.}
    \label{fig:results_deploeyed}
        \vspace{-0.4cm}
\end{figure}

\begin{table}[b]
\renewcommand{\arraystretch}{1.3}
\centering
\caption{Deployment localization accuracy of anchors given in \unit{\centi\meter}.}
\label{tab:resutls_field_deployment}
\begin{tabular}{@{}lrr@{}}
    \toprule
    Anchor Nr. & \ac{UWB}/\ac{GNSS}-fused & \ac{GNSS}-only \\ 
    \midrule

    1 & \qty{0.575}{\meter} & --  \\
    2 & \qty{0.273}{\meter} & --  \\
    3 & \qty{1.990}{\meter} & \qty{0.934}{\meter} \\
    4 & \qty{ 0.212}{\meter} & \qty{1.360}{\meter} \\
    5 & \qty{1.700}{\meter} & \qty{1.031}{\meter} \\
    6 & \qty{0.268}{\meter} & \qty{2.799}{\meter} \\

    \midrule
    RMSE & \qty{1.109}{\meter} & \qty{1.705}{\meter} \\
    \bottomrule
\end{tabular}
\end{table}

\section{Conclusion}\label{conclusion}
This paper extends the topic of \ac{UWB}-\ac{GNSS} fusion by introducing a low-power localization system designed to compensate for the inaccuracies of low-cost, low-power \ac{GNSS} modules. The proposed approach enables a scalable, battery-powered setup that can be easily deployed for semi-permanent installations requiring global localization capability. The suggested method demonstrates a sensor-fusion pipeline that combines inter-anchor \ac{UWB} ranging with \ac{GNSS} localization from only a subset of the anchors. Both simulation and field experiments show that this approach reduces the needed number of \ac{GNSS} equipped anchors to just three within a network of six anchors, while improving localization accuracy. In simulation, the \ac{RMSE} decreases from \qty{2.193}{\meter} for \ac{GNSS}-only localization to \qty{0.547}{\meter} with the fused method. In the field deployment, the \ac{RMSE} is reduced from \qty{1.705}{\meter} to \qty{1.109}{\meter}. Furthermore, the proposed approach substantially reduces system power consumption. A network of six anchors using the fusion method consumes only \qty{245.57}{\milli\watt}, compared to \qty{486.18}{\milli\watt} when all six anchors operate with active \ac{GNSS} and \ac{UWB} modules. Future work will focus on extending this approach to larger anchor networks and integrating high frequency tag tracking. Nonetheless, the presented system provides a foundational step towards scalable, low-power tracking solutions capable of global localization in larger and more complex environments.

\bibliographystyle{IEEEtran}
\bibliography{bib/references.bib}

\end{document}